\documentclass[11pt,a4paper]{article}

\usepackage[utf8]{inputenc}
\usepackage[T1]{fontenc}
\usepackage[margin=1in]{geometry}
\usepackage{amsmath,amssymb}
\usepackage{booktabs}
\usepackage{graphicx}
\usepackage{natbib}
\usepackage{xurl}
\usepackage{hyperref}
\usepackage{tikz}
\usetikzlibrary{arrows.meta,positioning,shapes.geometric,fit,backgrounds}

\hypersetup{
  colorlinks=true,
  linkcolor=blue!60!black,
  citecolor=blue!60!black,
  urlcolor=blue!60!black
}

\title{Pattern Recognition of Battery Material Dynamics in Global Trade Data}
\author{
  Muhammad Sukri Bin Ramli \\
  Asia School of Business, Kuala Lumpur, Malaysia \\
  \texttt{m.binramli@sloan.mit.edu}
}
\date{December 1, 2026}

\begin{document}

\maketitle

\begin{abstract}
Rapid industrial electrification has reorganized global trade in lithium, cobalt, nickel, graphite, manganese, and finished lithium-ion accumulators into a tightly coupled multi-tier network. Integrating $157{,}608$ annual bilateral flows (2017--2025) across 17 six-digit Harmonized System (HS) codes with $452{,}298$ monthly customs records (2021--2025), import-dependency flags, statutory tariff schedules, and mineral price indices, this study demonstrates why capability proximity governs both supply-chain concentration and 2025 trade-policy rerouting. Across $1{,}153$ active economy-years, three quantitative results establish the structural mechanism. First, non-negative matrix factorization paired with spherical clustering identifies four durable functional roles (silhouette score $0.6008$, bootstrap Adjusted Rand Index $0.9954$) exhibiting $88.73\%$ out-of-sample persistence into 2025. Second, downstream cell concentration nearly doubles ($\text{HHI}: 0.2021 \to 0.3873$), and \textbf{capability-based product-space proximity} consistently outperforms gravity, latent-factor, and neural link-prediction baselines when forecasting newly formed 2024 and 2025 corridors ($\text{AUROC}=0.9096$ and $0.9238$, $\text{Precision}@50=1.00$). Third, when 2025 statutory tariffs reach $173.4\%$ in North American Market NA-1, cell imports from East Asian Manufacturing Hub E-1 drop by $-\$4.55\text{B}$ ($-27.7\%$) and pivot directly along those predictable Asian capability hubs, while continuous-time stock-adjustment testing diagnoses irreversible post-2023 lithium supply hysteresis alongside monotonic logistic dominance capture in nickel intermediates ($60.0\%$ global share, out-of-sample $\text{MAE}=0.0313$).
\end{abstract}

\section{Introduction}

Electrification of passenger vehicles and utility-scale grid storage has transformed battery manufacturing into one of the most specialized physical supply networks in the world economy \citep{olivetti2017lithium,ouyang2024systematic}. Between 2017 and 2025, documented global trade spanning primary battery ores, refined chemical salts, finished lithium-ion accumulators, and spent cell scrap nearly quadrupled, rising from $\$45.15\text{B}$ in 2017 to a nominal peak of $\$197.27\text{B}$ in 2023 before settling at $\$166.01\text{B}$ in 2025 amidst sharp raw-material price deflation. Unlike single-stage agricultural or fossil commodities cleared on homogeneous spot exchanges, lithium-ion batteries traverse four sequential chemical and metallurgical boundaries whose capital gestation lags, bilateral opacity, and policy sensitivities vary sharply by processing tier \citep{ouyang2024systematic}.

Existing empirical studies generally examine individual layers in isolation, relying on single statistical archives that miss structural linkages between upstream resource concentration and downstream manufacturing resilience. Reconciled panels such as CEPII BACI maximize cross-country geographic completeness \citep{gaulier2010baci}, yet terminate with annual lags and suppress unilateral filings in opaque extractive corridors. Conversely, raw UN Comtrade monthly customs feeds expose sudden tariff shocks and maritime rerouting, yet suffer from sparse reporting symmetry in emerging recycling classifications \citep{fisman2004tax,javorcik2008differentiated}. Separate registries tabulate import dependency flags \citep{lefebvre2024geodep}, statutory tariff stacking \citep{guimbard2026tariffs}, and export controls \citep{usgs2026mcs}, leaving policymakers without an integrated empirical lens across stages.

To present a unified structural explanation rather than disconnected statistical tests, this study answers one focused research question: \emph{how do capability-driven role specialization, bipartite product-space proximity, and delayed capacity adjustments jointly govern concentration, emerging trade formation, and 2025 policy rerouting across global battery supply chains?} The central empirical contribution is predictive as well as descriptive: revealed product-space capability proximity forecasts exactly where new commercial trade corridors emerge out of sample ($\text{Precision}@50=1.00$), which explains why steep 2025 statutory tariffs redirect billions of dollars toward established Asian chemical hubs rather than creating non-hub suppliers overnight. To protect institutional neutrality across sovereign policy evaluations, every jurisdiction in prose, tables, and figures is identified via standardized macro-regional functional labels (for example, East Asian Manufacturing Hub E-1, Cell Producers E-2 and E-3, Southeast Asian Processing Hub SE-1, and North American Market NA-1).

Rather than treating each analytical tool as a standalone study, we organize the manuscript into one sequential three-stage empirical pipeline built atop a calibrated data foundation:
\begin{enumerate}
  \item \textbf{Foundation --- Reconciled Multi-Source Database and Data-Quality Audit (Section~2):} We merge BACI, Comtrade, GeoDep, statutory tariffs, USGS supply benchmarks, and mineral prices across 17 HS6 headings, combining bilateral mirror reconciliation and cross-source coverage auditing with non-circular mirror-opacity checks strictly as a supporting data-quality calibration justifying unilateral customs retention.
  \item \textbf{Stage I --- Industrial Role Specialization (Section~3):} Unsupervised NMF-based role clustering proves that economies occupy four persistent functional archetypes (Primary Extractors, Midstream Refiners, Integrated Cell Hubs, and Net Downstream Importers) capturing fixed refining and assembly capital.
  \item \textbf{Stage II --- Network Concentration and Product-Space Corridor Forecasting (Section~4):} Multi-layer topology exposes rising oligopolization ($\text{HHI}=0.3873$ in cells) and establishes the core forecasting result: product-space capability proximity predicts newly activated 2024--2025 corridors ($\text{AUROC}=0.9096$ and $0.9238$, $\text{Precision}@50=1.00$), outperforming gravity, latent factorization, and neural baselines.
  \item \textbf{Stage III --- Policy Rerouting and Structural Hysteresis Diagnostics (Section~5):} Capability lock-in governs fast billion-dollar 2025 tariff arbitrage across Asian hubs, while classical second-order stock-adjustment testing diagnoses irreversible post-2023 lithium supply hysteresis contrasting with predictable S-curve market capture in midstream nickel intermediates ($\text{MAE}=0.0313$).
\end{enumerate}

\section{Reconciled Data Infrastructure and Forensic Hygiene}

\subsection{Multi-Source Integration and Four-Tier Ontology}

Tracking cross-stage structural dependencies requires harmonizing HS 2017 and HS 2022 revisions across annual and monthly customs records under consistent physical boundaries \citep{olivetti2017lithium,usgs2026mcs}. Our database aggregates 17 six-digit HS headings into four technological stages summarized in Table~\ref{tab:ontology_audit}: (i) \emph{Upstream Ores and Concentrates} (\texttt{250410} natural graphite, \texttt{253090} spodumene and mineral substances n.e.c., \texttt{260200} manganese ores, \texttt{260400} nickel ores, \texttt{260500} cobalt ores); (ii) \emph{Midstream Chemicals and Precursors} (\texttt{282010} manganese dioxide, \texttt{282200} cobalt oxides/hydroxides, \texttt{282520} lithium oxide/hydroxide, \texttt{283324} nickel sulphates, \texttt{283691} lithium carbonates, \texttt{380110} artificial graphite, \texttt{750110} nickel mattes, \texttt{750120} nickel oxide sinters and mixed hydroxide precipitate); (iii) \emph{Downstream Battery Cells} (\texttt{850760} lithium-ion electric accumulators); and (iv) \emph{Circular Recovery} (\texttt{854913}, \texttt{854914}, \texttt{854919} sorted scrap, unsorted black mass, and spent cells introduced in 2022).

To eliminate single-source blind spots, CEPII BACI (version \texttt{V202601}, HS17 and HS22) provides mirror-reconciled FOB trade over 2017--2024 \citep{gaulier2010baci}, joined at exact $(i, j, k, t)$ keys to raw UN Comtrade exporter FOB and importer CIF declarations across 2017--2025, where 2025 operates as a held-out Comtrade extension. The resulting panel comprises $157{,}608$ annualized bilateral product flows and $452{,}298$ monthly customs records (2021--2025). Each flow links directly to CEPII GeoDep bilateral import-dependency flags across 2019--2022 \citep{lefebvre2024geodep}, Market NA-1 stacked ad valorem equivalent (AVE) tariff schedules for 2025--2026 \citep{guimbard2026tariffs}, World Bank monthly nominal mineral price indices (1960M01--2026M10), and annual USGS production benchmarks \citep{usgs2026mcs}.

\begin{table}[t]
\centering
\caption{Battery Value-Chain Ontology, Cumulative Trade (2017--2025), and Mirror Reporting Audit}
\label{tab:ontology_audit}
\resizebox{\textwidth}{!}{%
\begin{tabular}{lllrrc}
\toprule
Tier & Mineral / Chain & HS6 & Dyad-Years & Cum.\ Value ($\$ \text{B}$) & Two-Sided Mirror (\%) \\
\midrule
Upstream   & Natural Graphite     & 250410 & 10,681 &   4.71 & 46.16 \\
Upstream   & Spodumene / Min.\ n.e.c. & 253090 & 29,937 &  47.80 & 41.81 \\
Upstream   & Manganese Ores       & 260200 &  6,136 &  56.40 & 37.39 \\
Upstream   & Nickel Ores          & 260400 &  2,624 &  39.70 & 20.73 \\
Upstream   & Cobalt Ores          & 260500 &  1,256 &   1.53 & 14.49 \\
\midrule
Midstream  & Manganese Dioxide    & 282010 &  5,946 &   2.20 & 36.56 \\
Midstream  & Cobalt Oxides        & 282200 &  6,062 &  55.48 & 34.79 \\
Midstream  & Lithium Hydroxides   & 282520 &  5,684 &  22.63 & 33.64 \\
Midstream  & Nickel Sulphates     & 283324 &  6,575 &   9.30 & 41.52 \\
Midstream  & Lithium Carbonates   & 283691 &  6,184 &  31.10 & 42.43 \\
Midstream  & Artificial Graphite  & 380110 & 13,688 &  17.09 & 51.70 \\
Midstream  & Nickel Mattes        & 750110 &  1,587 &  53.98 & 15.12 \\
Midstream  & Nickel Intermediates & 750120 &  2,013 &  37.86 & 21.81 \\
\midrule
Downstream & Li-Ion Cells / Packs & 850760 & 56,545 & 671.63 & 51.77 \\
\midrule
Circular   & Sorted Li-Ion Scrap  & 854913 &    608 &   0.12 & 20.39 \\
Circular   & Black Mass / Unsorted & 854914 &   530 &   0.12 & 13.02 \\
Circular   & Other Cell Scrap     & 854919 &  1,275 &   0.68 & 12.55 \\
\bottomrule
\end{tabular}%
}
\end{table}

\subsection{Anonymization Protocol and Bilateral Reporting Symmetry}

While econometric estimation runs over exact sovereign ISO3 identifiers, all empirical narratives adopt consistent functional-regional designations to preserve neutral policy analysis. Before modeling network behavior, systematic bilateral mirror reconciliation and cross-source coverage auditing (full tier breakdowns in Appendix~\ref{app:mirror}) expose sharp reporting heterogeneity across value-chain positions. Downstream cells (\texttt{850760}) achieve $51.77\%$ two-sided declarations, whereas cobalt ores (\texttt{260500}: $14.49\%$), nickel mattes (\texttt{750110}: $15.12\%$), and unsorted black mass (\texttt{854914}: $13.02\%$) remain predominantly single-sided. Cumulative absolute mirror valuation discrepancies across 2017--2025 reach $\$269.14\text{B}$ in downstream cells and $\$137.17\text{B}$ in midstream chemicals. Reconciling BACI against raw Comtrade over 2017--2024 demonstrates $94.77\%$--$95.98\%$ agreement on non-circular flows, yet Comtrade preserves multi-billion-dollar unilateral flows absent from reconciled matrices---most visibly cobalt hydroxide shipments (\texttt{282200}) from Central African Producer AF-1 to Manufacturing Hub E-1 totaling $\$3.32\text{B}$ in 2024 and $\$2.66\text{B}$ in 2023. Simultaneously, GeoDep concentration flags cluster in midstream lithium salts ($362$ records) and upstream cobalt ($74$ records), motivating explicit pre-modeling opacity diagnostics.

\begin{figure}[t]
\centering
\includegraphics[width=\textwidth]{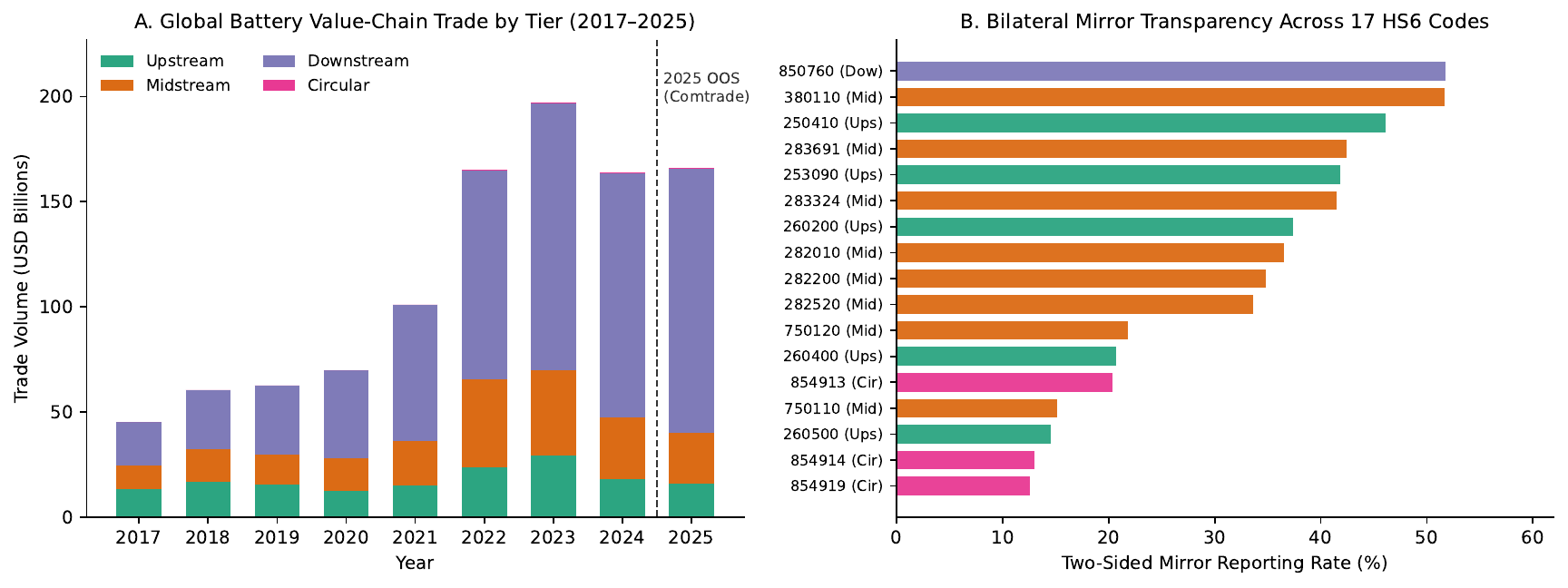}
\caption{Global battery trade evolution across four harmonized value-chain tiers (2017--2025) and bilateral customs reporting symmetry across 17 six-digit HS headings.}
\label{fig:fig1}
\end{figure}

Figure~\ref{fig:fig1} summarizes the empirical scope of the harmonized panel. Panel~A documents rapid downstream expansion from $\$20.60\text{B}$ in 2017 to $\$127.32\text{B}$ in 2023 and $\$125.60\text{B}$ in 2025, alongside contracting nominal mineral valuations after 2023. Panel~B arrays all 17 HS headings by two-sided mirror visibility, revealing the structural divide between transparent cell commerce and opaque primary/recycling corridors.

\subsection{Forensic Calibration of Mirror Opacity via Non-Circular Diagnostics}

To determine whether peripheral reporting gaps distort network inference or correspond systematically to physical trade structure, we implement a calibrated unsupervised data-hygiene ensemble combining a 300-tree Isolation Forest ($\text{contamination}=0.05$) \citep{liu2008isolation,chandola2009anomaly}, linear PCA reconstruction MSE, and a PyTorch bottleneck MLP autoencoder ($d \to 16 \to 5 \to 16 \to d$) combined by uniform rank averaging over RobustScaler-clipped features. Avoiding evaluation circularity is paramount: we train strictly on 2017--2022 data ($N=827$) using only non-circular physical ratios (midstream-to-upstream input coupling, transit import/export symmetry, and log unit-value variance across tiers) while omitting all mirror-reporting indicators, then evaluate out of sample across 2023--2025 ($N=386$) against high-opacity jurisdiction labels ($N_{\text{pos}}=223$) and independent USGS statutory export-control records ($N_{\text{pos}}=30$) \citep{usgs2026mcs}.

\begin{table}[t]
\centering
\caption{Forensic Data-Hygiene Audit: Out-of-Sample Opacity and Export-Control Calibration (2023--2025, $N=386$)}
\label{tab:hygiene_calib}
\resizebox{\textwidth}{!}{%
\begin{tabular}{llcccc}
\toprule
Diagnostic Benchmark & Feature Specification & Positives & AUROC (95\% CI) & AUPRC (95\% CI) & Log-Volume Baseline ($p$) \\
\midrule
High Mirror Opacity & Physical Holdout (No Mirror Feats.) & 223 & 0.6616 [0.6092, 0.7118] & 0.7521 [0.7089, 0.7991] & 0.1583 ($p=0.001$) \\
USGS Export Control & Full Multi-Signal Ensemble        &  30 & 0.6408 [0.5514, 0.7192] & 0.1073 [0.0890, 0.1449] & 0.6635 ($p=0.843$) \\
USGS Export Control & Physical Holdout (No Mirror Feats.) &  30 & 0.6224 [0.5338, 0.7015] & 0.1000 [0.0839, 0.1354] & 0.6635 ($p=0.723$) \\
Dyad Mirror Gap ($\ge\$5\text{M}$) & Bilateral Physical Holdout & -- & 0.5041 & -- & 0.4301 \\
Dyad GeoDep ($\ge\$5\text{M}$)     & Bilateral Physical Holdout & -- & 0.5490 & -- & -- \\
\bottomrule
\end{tabular}%
}
\end{table}

Table~\ref{tab:hygiene_calib} establishes a realistic, bounded role for anomaly scoring within battery trade analytics. Even after stripping all mirror variables, physical coupling and transit imbalances isolate opaque-reporting jurisdictions with moderate but statistically reliable separation ($\text{AUROC}=0.6616$, $\text{AUPRC}=0.7521$), beating the naive log-volume baseline ($\text{AUROC}=0.1583$, $p=0.001$) because single-sided reporting concentrates in smaller processing intermediaries rather than high-volume incumbents. Conversely, physical trade anomalies neither outpredict USGS export restrictions ($\text{AUROC}=0.6224$ vs.\ volume baseline $0.6635$, $p=0.723$) nor separate bilateral mirror gaps ($0.5041$) without explicit statutory metadata. Accordingly, we treat anomaly scoring strictly as an audit diagnostic that justifies retaining unilateral Comtrade flows alongside BACI before advancing to structural role, network, and dynamic modeling.

\section{Stage I: Structural Specialization Across Value-Chain Roles}

Before analyzing network topology or tariff adjustments, an essential empirical question is whether economies drift continuously along the battery value chain or lock into discrete functional specializations. For every economy-year recording at least $\$5\text{M}$ in cumulative battery trade ($N=1{,}153$ observations over 2017--2025), we construct a 13-dimensional feature matrix uniting proportional tier and mineral shares with $L_2$-normalized log-intensity trade profiles across all four tiers and five mineral chains. Normalized profiles are projected onto Non-Negative Matrix Factorization (\texttt{NMF}, \texttt{nndsvda}) embeddings and partitioned via spherical $K$-means over $K \in \{3,\dots,8\}$ across 20 random NMF seeds and 30 repeated $80\%$ subsampling bootstraps, cross-checked against full-covariance Gaussian Mixture Models (\texttt{GMM}).

\begin{table}[t]
\centering
\caption{Stage I Role Selection ($K=3\dots 8$) and Optimal $K=4$ Economic Role Centroids}
\label{tab:roles}
\resizebox{\textwidth}{!}{%
\begin{tabular}{ccccccccc}
\toprule
\multicolumn{9}{c}{\textbf{Panel A: Cluster Count Selection and Stability Diagnostics ($N=1{,}153$)}} \\
\midrule
$K$ & Silhouette & Davies--Bouldin & Calinski--Harabasz & \multicolumn{2}{c}{20-Seed ARI ($\mu \pm \sigma$)} & \multicolumn{2}{c}{Bootstrap ARI ($\mu \pm \sigma$)} & Structural Resolution \\
\midrule
3 & 0.6136 & 0.5403 & 1869.64 & \multicolumn{2}{c}{$0.8865 \pm 0.0933$} & \multicolumn{2}{c}{$0.9960 \pm 0.0067$} & Merges Refiners \& Extractors \\
\textbf{4} & \textbf{0.6008} & \textbf{0.5272} & \textbf{1294.29} & \multicolumn{2}{c}{$\mathbf{0.8782 \pm 0.0795}$} & \multicolumn{2}{c}{$\mathbf{0.9954 \pm 0.0049}$} & \textbf{Optimal Division (GMM ARI $0.7550$)} \\
5 & 0.4994 & 0.6921 &  761.37 & \multicolumn{2}{c}{$0.8160 \pm 0.1238$} & \multicolumn{2}{c}{$0.9730 \pm 0.0227$} & Silhouette Degradation \\
6 & 0.4623 & 0.7766 &  563.31 & \multicolumn{2}{c}{$0.7687 \pm 0.1320$} & \multicolumn{2}{c}{$0.9806 \pm 0.0133$} & Over-fragmented \\
7 & 0.4359 & 0.8064 &  424.18 & \multicolumn{2}{c}{$0.7805 \pm 0.0975$} & \multicolumn{2}{c}{$0.9800 \pm 0.0102$} & Fragmented Niche Nodes \\
8 & 0.3950 & 1.0307 &  368.69 & \multicolumn{2}{c}{$0.6027 \pm 0.1249$} & \multicolumn{2}{c}{$0.9180 \pm 0.0962$} & Seed Instability \\
\midrule
\multicolumn{9}{c}{\textbf{Panel B: $K=4$ Supply-Chain Role Centroids (Mean Annual Flow in USD Millions)}} \\
\midrule
Role & $n$ & Exp.\ Up & Exp.\ Mid & Exp.\ Down & Imp.\ Up & Imp.\ Mid & Imp.\ Down & Industrial Archetype \\
\midrule
0 & 580 &  20.1 &  25.6 &  188.3 &  30.3 &  42.4 & 837.6 & Net Downstream Importers \\
1 & 162 & 225.2 & 959.5 &   61.2 &  62.0 & 100.9 & 165.7 & Midstream Refining Specialists \\
2 & 284 &  34.9 & 139.0 & 1888.2 & 458.0 & 579.2 & 422.9 & Integrated Cell \& Cathode Hubs \\
3 & 127 & 795.7 &  38.4 &    5.0 &  10.8 &  71.9 & 177.5 & Primary Extraction Specialists \\
\bottomrule
\end{tabular}%
}
\end{table}

\begin{figure}[t]
\centering
\includegraphics[width=\textwidth]{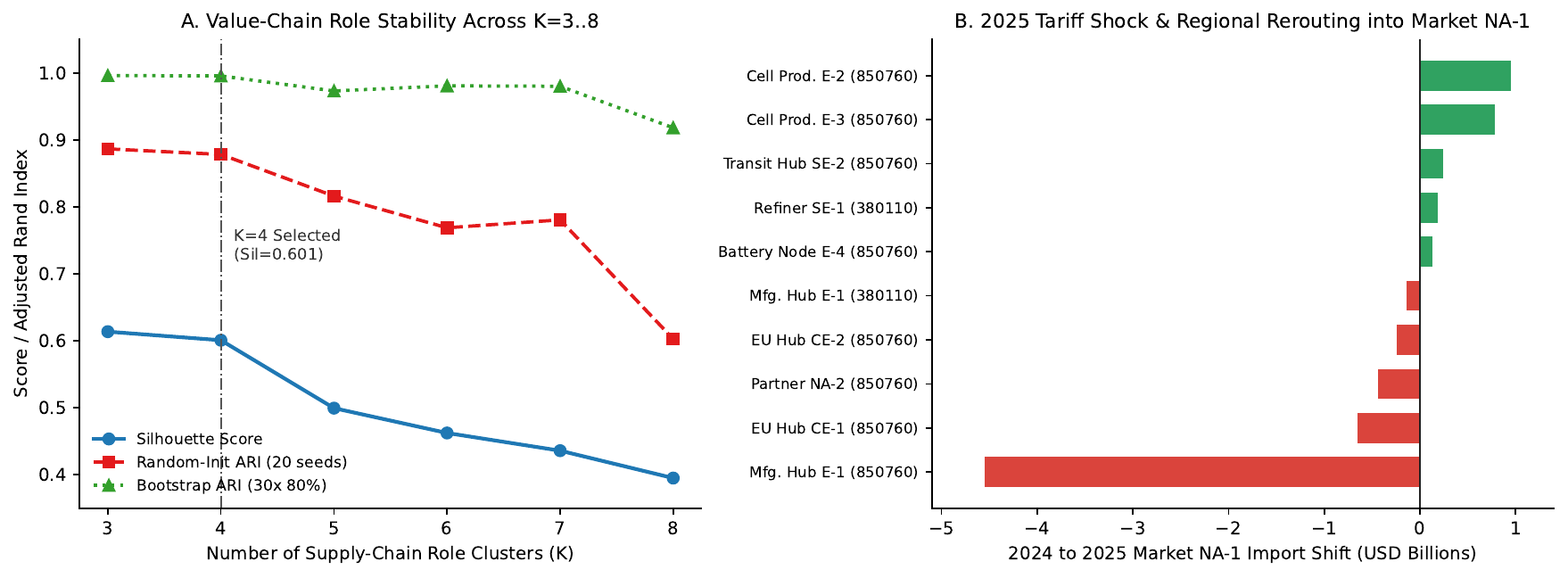}
\caption{Cluster stability across candidate supply-chain role counts $K=3\dots 8$ (Panel A) and anonymized 2024--2025 Market NA-1 bilateral import shifts following statutory tariff increases (Panel B).}
\label{fig:fig2}
\end{figure}

As Table~\ref{tab:roles} and Figure~\ref{fig:fig2}A confirm, $K=4$ offers the clearest balance between geometric separation ($\text{Silhouette}=0.6008$, minimal Davies--Bouldin $=0.5272$) and economic interpretability, exhibiting near-perfect resampling consistency ($\text{Bootstrap ARI}=0.9954$) and high concordance with GMM assignments ($\text{ARI}=0.7550$) before dropping sharply at $K=5$ ($\text{Silhouette}=0.4994$). Evaluated strictly out of sample on 2025 Comtrade profiles ($N=142$), functional roles persist strongly ($\text{ARI}=0.6883$, with $88.73\%$ of active economies retaining their 2024 assignment), demonstrating that national roles reflect fixed smelting and cell-fabrication capital rather than short-term commodity swings. Over longer horizons comparing 2017--2020 against 2021--2025 ($N=126$), lower concordance ($\text{ARI}=0.3806$) registers genuine industrial upgrading---most notably Central European Hub CE-1 climbing from Role~0 in 2017 to Role~2 (Integrated Cell Hub) across 2018--2025 following gigafactory commissioning. Economically, Cluster~3 ($n=127$, such as Oceania OC-1) anchors raw ore supply ($\$795.7\text{M}$ mean upstream exports), Cluster~1 ($n=162$, including Refiner SE-1, Andean LA-1, and Central AF-1) processes refined salts ($\$959.5\text{M}$ midstream exports), Cluster~2 ($n=284$, including Manufacturing Hub E-1 and Cell Producers E-2 and E-3) converts $\$1.04\text{B}$ of imported ores and precursors into $\$1.89\text{B}$ of downstream cells, and Cluster~0 ($n=580$, led by Market NA-1 and Western EU Hub EU-1) absorbs final accumulator demand ($\$837.6\text{M}$ mean imports).

Figure~\ref{fig:fig2} connects Stage~I structural specialization directly to Stage~III tariff responsiveness: while economy-level industrial roles exhibit nearly $90\%$ year-to-year stability (Panel~A), bilateral trade flows inside Downstream cells and Midstream anodes reallocate swiftly across existing Cluster~2 and Cluster~1 hubs once policy wedges widen (Panel~B, analyzed in Section~\ref{sec:rerouting}).

\section{Stage II: Network Concentration and Product-Space Corridor Forecasting}

\subsection{Rising Oligopolization and Topological Choke Points}

Having established four functional roles, we represent each supply tier $L \in \{\text{Upstream},\allowbreak \text{Midstream},\allowbreak \text{Downstream},\allowbreak \text{Circular}\}$ annually as a directed weighted graph $G_t^{(L)} = (V_t^{(L)},\allowbreak E_t^{(L)},\allowbreak W_t^{(L)})$ \citep{barigozzi2010multinetwork,ouyang2024systematic}. Figure~\ref{fig:fig3}A documents a sharp topological divergence across stages between 2017 and 2025. Even as downstream cell adoption broadened globally to $209$ participating economies and $2{,}389$ active corridors in 2025, exporter Herfindahl--Hirschman concentration ($\text{HHI}$) nearly doubled from $0.2021$ to $0.3873$. Midstream refining followed an identical monotonic path, more than doubling from $0.0696$ to $0.1817$. By contrast, upstream ore concentration spiked only transiently during the 2022--2023 price boom ($\text{HHI}=0.2796$) before reverting to $0.1214$ in 2025, while fledgling circular scrap networks exhibited extreme concentration ($\text{HHI}=0.3826$) across just $50$ trading nations and $89$ corridors.

\begin{table}[t]
\centering
\caption{Stage II Multi-Layer Network Chokepoints (2025) and Out-of-Sample Corridor Link Prediction (Train $\le 2023$)}
\label{tab:network_linkpred}
\resizebox{\textwidth}{!}{%
\begin{tabular}{llcccc}
\toprule
\multicolumn{6}{c}{\textbf{Panel A: Top-3 Weighted Betweenness Chokepoints by Value-Chain Layer (2025)}} \\
\midrule
Tier & Rank 1 Hub (Betw., PR) & Rank 2 Hub (Betw., PR) & Rank 3 Hub (Betw., PR) & Nodes / Edges & Exporter HHI \\
\midrule
Upstream   & Mfg.\ Hub E-1 (0.461, 0.176) & Market NA-1 (0.120, 0.046) & West EU Hub EU-1 (0.108, 0.040) & 138 / 1,007 & 0.1214 \\
Midstream  & Mfg.\ Hub E-1 (0.379, 0.139) & Market NA-1 (0.110, 0.069) & Cell Prod.\ E-2 (0.099, 0.077)  & 108 / 867   & 0.1817 \\
Downstream & Mfg.\ Hub E-1 (0.366, 0.023) & West EU Hub EU-1 (0.210, 0.076) & Market NA-1 (0.089, 0.108)  & 209 / 2,389 & 0.3873 \\
Circular   & West EU Hub EU-1 (0.131, 0.044) & Market NA-1 (0.083, 0.051) & Maritime EU-2 (0.040, 0.032) &  50 / 89   & 0.3826 \\
\midrule
\multicolumn{6}{c}{\textbf{Panel B: Strictly Out-of-Sample Emerging Trade Link Prediction ($\ge\$1\text{M}$ New Corridors)}} \\
\midrule
Model Architecture & 2024 AUROC (95\% CI) & 2024 AUPRC / P@50 & 2025 AUROC (95\% CI) & 2025 AUPRC / P@50 & Perm.\ $p$ vs.\ Gravity \\
\midrule
\textbf{Product-Space Proximity} & \textbf{0.9096} [0.892, 0.927] & \textbf{0.8426} / \textbf{1.00} & \textbf{0.9238} [0.911, 0.937] & \textbf{0.8684} / \textbf{1.00} & Outperforms \\
Neural Bipartite Net       & 0.9019 [0.886, 0.917] & 0.7585 / 0.92 & 0.9076 [0.896, 0.919] & 0.7545 / 0.92 & 0.573 (24) / 0.135 (25) \\
Gravity Structural Baseline & 0.8875 [0.871, 0.905] & 0.7071 / 0.84 & 0.8758 [0.861, 0.889] & 0.6947 / 0.92 & Reference Baseline \\
NMF Latent Factorization   & 0.8716 [0.852, 0.891] & 0.6783 / 0.80 & 0.8680 [0.854, 0.882] & 0.6568 / 0.74 & Comparable \\
Truncated SVD              & 0.8166 [0.787, 0.841] & 0.6337 / 0.72 & 0.8282 [0.809, 0.847] & 0.6413 / 0.78 & 0.008 (24) / 0.026 (25) \\
\bottomrule
\end{tabular}%
}
\end{table}

Table~\ref{tab:network_linkpred} Panel~A locates exact cross-tier topological bottlenecks using weighted betweenness centrality in 2025. East Asian Manufacturing Hub E-1 forms the primary structural bridge across every manufacturing tier, holding leading betweenness scores in Upstream ores ($0.4612$, PageRank $0.1762$), Midstream chemicals ($0.3793$, PageRank $0.1385$), and Downstream cells ($0.3663$, PageRank $0.0226$). Secondary distribution hubs include Western EU Hub EU-1 ($0.2098$ Downstream) and Market NA-1 ($0.1203$ Upstream, $0.1096$ Midstream). Notably, brokerage in Circular scrap shifted rapidly away from 2024 leaders Maritime Hub EU-2 ($0.2383$) and Cell Producer E-3 ($0.1806$) toward Western EU Hub EU-1 ($0.1314$) and Market NA-1 ($0.0833$) in 2025 as domestic black-mass shredding capacity scaled regionally.

\subsection{Product-Space Capabilities Outpredict Gravity in Emerging Corridors}

To test what drives the formation of new bilateral battery trade corridors at commercial scale ($\ge \$1\text{M}$), we train five distinct link predictors strictly on pre-2024 trade interactions ($\le 2023$) plus time-invariant geodesic distances, then forecast out of sample over $504$ newly activated 2024 corridors ($N=2{,}016$ balanced evaluations) and $757$ newly activated 2025 corridors ($N=3{,}028$). In intuitive terms, this experiment evaluates whether new supplier relationships form primarily because partners are large and nearby (structural gravity and latent factorization), or because exporters already possess revealed comparative advantage in chemically adjacent battery precursors \citep{hidalgo2007product,hidalgo2009building,kipf2016variational}.

\begin{figure}[t]
\centering
\includegraphics[width=\textwidth]{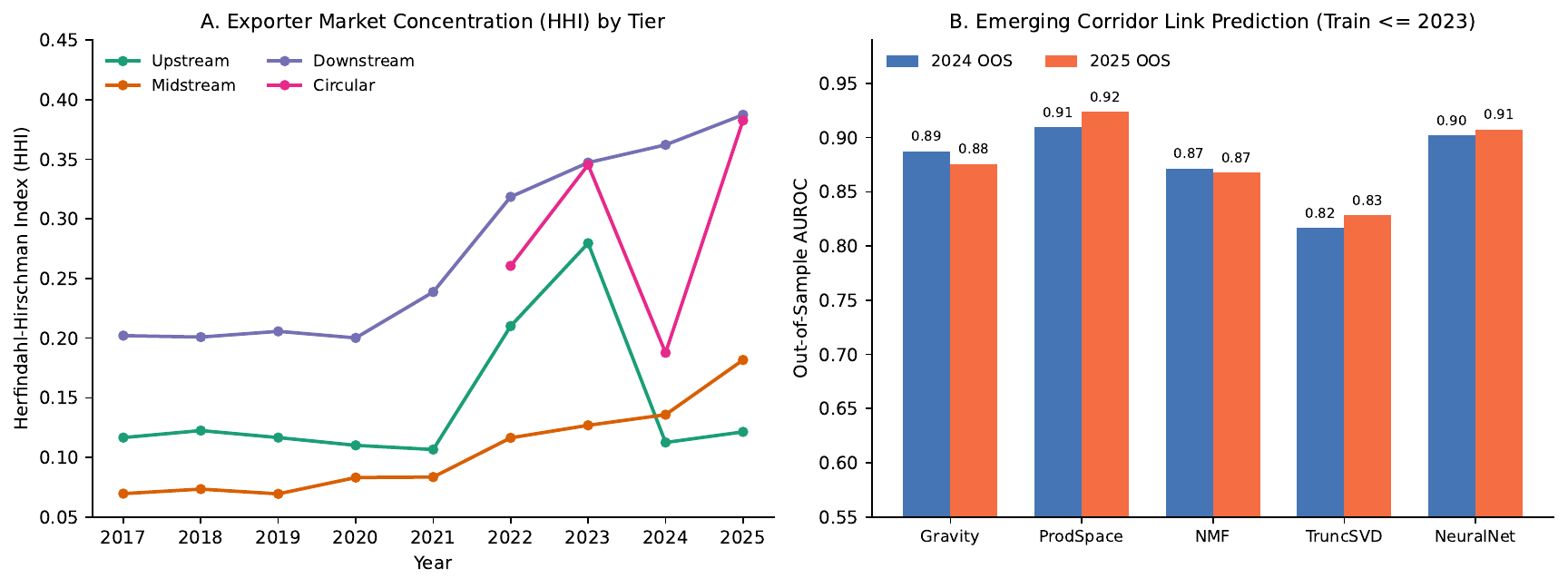}
\caption{Annual exporter Herfindahl--Hirschman concentration across four value-chain tiers (Panel A) and out-of-sample emerging corridor AUROC across five link predictors trained up to 2023 (Panel B).}
\label{fig:fig3}
\end{figure}

Table~\ref{tab:network_linkpred} Panel~B and Figure~\ref{fig:fig3}B deliver a decisive empirical verdict. Product-Space Proximity achieves the highest out-of-sample discrimination across every metric in both 2024 ($\text{AUROC}=0.9096$, $\text{AUPRC}=0.8426$, Precision$@50=1.00$) and 2025 ($\text{AUROC}=0.9238$, $\text{AUPRC}=0.8684$, Precision$@50=1.00$), substantially exceeding physical gravity ($\text{AUPRC}=0.7071$ in 2024 and $0.6947$ in 2025). The Neural Bipartite Multi-Layer Perceptron ranks second ($\text{AUROC}=0.9019$ and $0.9076$, Precision$@50=0.92$), though permutation tests confirm its AUROC margin over gravity falls inside sampling uncertainty ($p=0.573$ in 2024; $p=0.135$ in 2025), whereas linear Truncated SVD degrades significantly below gravity ($p=0.008$ and $p=0.026$). New commercial battery corridors do not materialize smoothly with market size; they emerge along pre-existing chemical capability adjacencies.

Figure~\ref{fig:fig3} underscores the strategic policy implication of Stage~II: because downstream manufacturing concentration continues climbing (Panel~A) and new trade links track historical capability proximity into 2025 (Panel~B), abrupt trade restrictions cannot conjure non-hub suppliers overnight---they must reroute through existing Asian and European chemical hubs.

\section{Stage III: Policy Rerouting and Delayed-Feedback Dynamics}

\subsection{2025 Statutory Tariff Stacking and Fast Regional Arbitrage}
\label{sec:rerouting}

Linking Market NA-1 bilateral import schedules in 2024--2025 against statutory ad valorem equivalent (AVE) tariff increments compiled by CEPII \citep{guimbard2026tariffs} provides a direct natural experiment on how a locked-in capability network responds to severe policy wedges (Figure~\ref{fig:fig2}B and Table~\ref{tab:tariffs}). When statutory AVE barriers in Market NA-1 spiked from $28.4\%$ to $173.4\%$ on lithium-ion cells (\texttt{850760}) and from $31.85\%$ to $176.85\%$ on artificial graphite (\texttt{380110}) sourced from Manufacturing Hub E-1, annual cell inflows from E-1 retracted by $-\$4{,}552.0\text{M}$ ($-27.7\%$) alongside synthetic graphite contractions of $-\$136.1\text{M}$ ($-48.1\%$). Concurrently, Market NA-1 imports declined from European partners EU Hub CE-1 ($-\$650.3\text{M}$, $-65.2\%$) and CE-2 ($-\$242.9\text{M}$, $-37.7\%$) as well as Partner NA-2 ($-\$436.6\text{M}$, $-57.9\%$).

\begin{table}[t]
\centering
\caption{Stage IIIA Policy Shock: Largest 2024$\to$2025 Market NA-1 Bilateral Import Shifts with CEPII Stacked AVE}
\label{tab:tariffs}
\resizebox{\textwidth}{!}{%
\begin{tabular}{llcccc}
\toprule
Partner Functional Archetype & HS6 Product (Tier) & 2024 ($\$ \text{M}$) & 2025 ($\$ \text{M}$) & Shift ($\$ \text{M}$, \%) & Baseline $\to$ Peak AVE (\%) \\
\midrule
Mfg.\ Hub E-1    & 850760 (Downstream) & 16,457.9 & 11,906.0 & $-4,552.0$ ($-27.7\%$) & $28.4 \to 173.4$ \\
EU Hub CE-1      & 850760 (Downstream) &    996.9 &    346.6 &   $-650.3$ ($-65.2\%$) & $3.4 \to 23.4$ \\
Partner NA-2     & 850760 (Downstream) &    753.6 &    316.9 &   $-436.6$ ($-57.9\%$) & $0.0 \to 35.0$ \\
EU Hub CE-2      & 850760 (Downstream) &    644.9 &    402.0 &   $-242.9$ ($-37.7\%$) & $3.4 \to 23.4$ \\
Mfg.\ Hub E-1    & 380110 (Midstream)  &    282.9 &    146.9 &   $-136.1$ ($-48.1\%$) & $31.85 \to 176.85$ \\
\midrule
Cell Prod.\ E-2  & 850760 (Downstream) &  1,339.6 &  2,293.6 &   $+954.0$ ($+71.2\%$) & $0.0 \to 25.0$ \\
Cell Prod.\ E-3  & 850760 (Downstream) &  1,765.5 &  2,552.1 &   $+786.7$ ($+44.6\%$) & $3.4 \to 27.4$ \\
Transit Hub SE-2 & 850760 (Downstream) &    334.8 &    580.7 &   $+245.9$ ($+73.5\%$) & $3.4 \to 27.4$ \\
Refiner SE-1     & 380110 (Midstream)  &      0.5 &    183.0 &   $+182.5$ ($+18{,}251\%$) & $0.0 \to 32.0$ \\
Battery Node E-4 & 850760 (Downstream) &    262.1 &    390.1 &   $+128.0$ ($+48.8\%$) & -- \\
\bottomrule
\end{tabular}%
}
\end{table}

Crucially, total import reliance did not vanish; it pivoted within twelve months directly along the Stage~I and Stage~II Asian capability hubs facing lower tariff peaks ($25.0\%$--$32.0\%$ AVE). Cell Producer E-2 increased shipments to Market NA-1 by $+\$954.0\text{M}$ ($+71.2\%$), Cell Producer E-3 added $+\$786.7\text{M}$ ($+44.6\%$), Southeast Asian Transit Hub SE-2 rose $+\$245.9\text{M}$ ($+73.5\%$), and Battery Node E-4 expanded $+\$128.0\text{M}$ ($+48.8\%$). In midstream anodes (\texttt{380110}), Refiner SE-1 stepped into the tariff vacuum by scaling exports from $\$0.51\text{M}$ in 2024 to $\$183.02\text{M}$ in 2025. As predicted by Product-Space proximity in Section~4.2, import substitution clustered strictly in economies already holding allied refining or cell plants.

\subsection{Counterfactual Hysteresis Diagnostics and S-Curve Dominance}

\begin{figure}[t]
\centering
\resizebox{\textwidth}{!}{%
\begin{tikzpicture}[
  node distance=2.0cm and 3.1cm,
  block/.style={rectangle, rounded corners=4pt, draw=blue!50!black, fill=blue!5, thick, minimum width=3.0cm, minimum height=1.1cm, align=center, font=\small},
  stock/.style={rectangle, draw=teal!60!black, fill=teal!7, very thick, minimum width=3.1cm, minimum height=1.1cm, align=center, font=\small\bfseries},
  delay/.style={diamond, aspect=2.1, draw=orange!70!black, fill=orange!8, thick, align=center, font=\footnotesize},
  arr/.style={-{Stealth[length=2.8mm]}, thick, draw=black!75}
]
  \node[block] (demand) {Downstream EV \&\\Grid Demand ($D_t$)};
  \node[stock, right=of demand] (price) {Mineral Scarcity \&\\Price Index ($P_t$)};
  \node[block, right=of price] (expect) {Profitability\\Expectations ($E_t$)};
  \node[delay, below=1.8cm of expect] (capex) {Gestation Delay\\($\tau_{\text{mine}},\tau_{\text{ref}}$)};
  \node[stock, left=of capex] (supply) {Installed Refining \&\\Mine Stock ($S_t$)};
  \node[block, left=of supply] (subst) {LFP / Recycling\\Elasticity ($R_t$)};

  \draw[arr] (demand) -- node[above, font=\footnotesize] {$(+)$} (price);
  \draw[arr] (price) -- node[above, font=\footnotesize] {$(+)$} (expect);
  \draw[arr] (expect) -- node[right, font=\footnotesize] {CapEx $(+)$} (capex);
  \draw[arr] (capex) -- node[above, align=center, font=\footnotesize] {Lagged\\Additions $(+)$} (supply);
  \draw[arr] (supply) -- node[right, font=\footnotesize] {Balancing $(-)$} (price);
  \draw[arr] (price.south west) to[bend right=18] node[above left, font=\footnotesize, pos=0.52] {Substitution $(-)$} (subst.north);
  \draw[arr] (subst) -- node[above, font=\footnotesize] {Net Relief} (supply);
\end{tikzpicture}%
}
\caption{Classical stock-adjustment and expectation-delay feedback structure parameterized under S-E-E-D notation.}
\label{fig:seed_arch}
\end{figure}
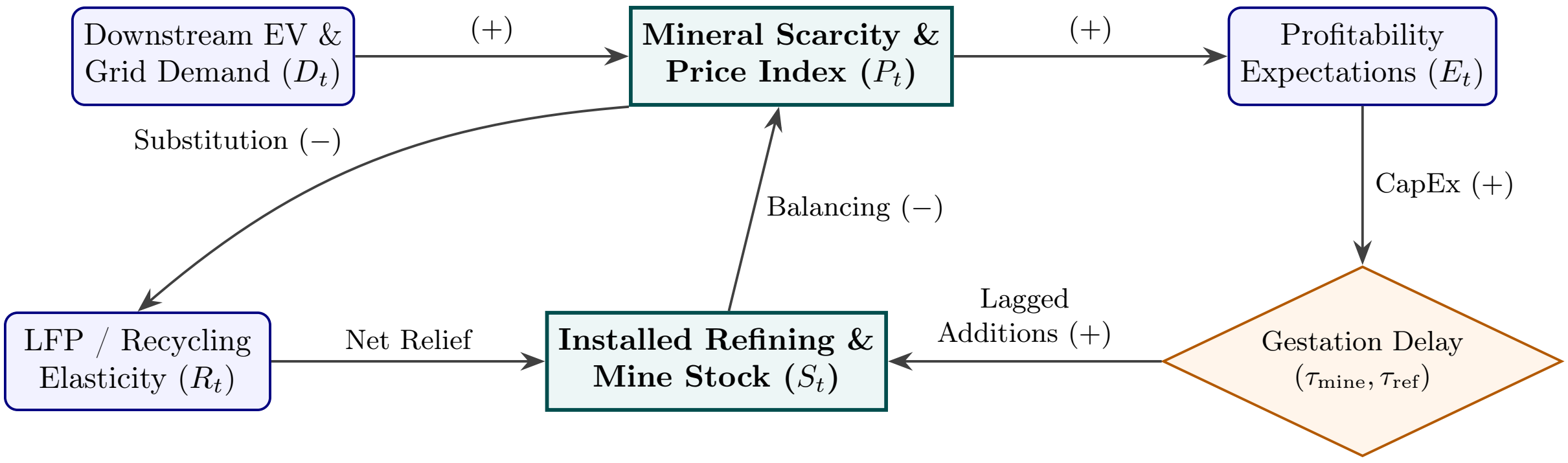

While tariffs trigger rapid bilateral routing over months, underlying mineral supply capacity evolves on multi-year capital cycles governed by classical continuous-time System Dynamics \citep{forrester1961industrial,meadows1970dynamics,sterman2000business} and supply-chain bullwhip propagation \citep{lee1997information}. Using the compact \emph{Stock--Elasticity--Expectation--Delay} (S-E-E-D) notation \citep{ramli2026seed} as a structured parameterization of classical second-order stock-adjustment loops, Figure~\ref{fig:seed_arch} illustrates the two opposing mechanisms governing global mineral markets. When downstream cell manufacturing accelerates, permitting and refinery commissioning delays ($\tau_{\text{mine}},\tau_{\text{ref}}$) prevent instantaneous supply clearing. Spot price scarcity inflates expected profitability, driving lumpy capital commitments that arrive years later---precisely after elevated prices have induced chemistry substitution toward LFP cathodes and scrap recovery---forcing prices into an underdamped downward overshoot. Conversely, targeted state-backed refining infrastructure compresses commissioning lags locally, producing monotonic logistic S-curve market capture \citep{meadows1970dynamics}.

Rather than deploying linear second-order dynamics as a naive spot-price forecasting engine, we use it as a \textbf{counterfactual test of structural reversibility vs.\ sunk-capital hysteresis}. Estimating the closed-form underdamped step response strictly over the boom window ($2020\text{M}01\text{--}2023\text{M}06$, $42$ months) yields baseline $y_0 = 69.97$, equilibrium step $\Delta y_\infty = 353.15$, natural frequency $\omega_n = 0.211\text{ rad/month}$, onset $t_0 = 15.63\text{ months}$, settling time $\text{AT} = 68.49\text{ months}$, and heavily underdamped damping $\zeta = 0.0692 \ll 1$ ($R^2 = 0.9397$):
\begin{equation}
\hat{P}_t = y_0 + \Delta y_\infty \left[ 1 - e^{-\zeta \omega_n \Delta t} \left( \cos(\omega_d \Delta t) + \frac{\zeta}{\sqrt{1-\zeta^2}} \sin(\omega_d \Delta t) \right) \right] \mathbf{1}_{\{t \ge t_0\}},
\label{eq:seed_step}
\end{equation}
where $\Delta t = \max(t - t_0, 0)$ and $\omega_d = \omega_n \sqrt{1 - \zeta^2}$. If global mineral adjustment remained linearly reversible after mid-2023, out-of-sample projection over $2023\text{M}07\text{--}2025\text{M}12$ ($30$ months) should execute a damped secondary rebound around its equilibrium trend. Instead, empirical persistence stays flat near the floor ($\text{RMSE}=290.31$), leaving the symmetric counterfactual above realized prices ($\text{RMSE}=335.81$, $\text{MAE}=289.58$, Figure~\ref{fig:fig4}A). That departure provides quantitative diagnostic evidence of \textbf{structural hysteresis}: irreversible sunk refining capacity ($\tau_{\text{exit}} \gg \tau_{\text{entry}}$) paired with chemistry switching toward LFP pinned mineral prices onto a permanent post-boom floor rather than permitting symmetric recovery.

\begin{table}[t]
\centering
\caption{Stage IIIB Counterfactual Hysteresis, S-Curve Forecast Accuracy, and Monthly Chow Tests}
\label{tab:seed_breaks}
\resizebox{\textwidth}{!}{%
\begin{tabular}{llcccc}
\toprule
\multicolumn{6}{c}{\textbf{Panel A: Classical Continuous-Time Dynamic Diagnostics}} \\
\midrule
Series (Estimation Window) & Diagnostic Role & Key Estimated Parameters & Fit ($R^2$) & OOS Window & OOS Counterfactual / Error \\
\midrule
Lithium Price Index (2020M01--2023M06) & Hysteresis Counterfactual & $\zeta=0.0692$, $\omega_n=0.211$, $\text{AT}=68.49\text{ mo}$ & 0.9397 & 2023M07--2025M12 & $\text{RMSE}=335.81$ (vs.\ Floor $290.31$) \\
Hub SE-1 Nickel Interm.\ Share (2017--2023) & Logistic Share Forecast & $r=0.3336\text{/yr}$, $t_{\text{mid}}=2023.95$, $K=1.0$ & -- & 2024--2025 & $\text{MAE}=0.0313$ ($3.13\text{ pp}$) \\
\midrule
\multicolumn{6}{c}{\textbf{Panel B: Monthly Customs Structural-Break Chow Tests (2021M01--2025M12)}} \\
\midrule
Monthly Series Tested & Regime Break Date & Pre-Break Mean & Post-Break Mean & Shift (\%) & Chow $F$-Statistic \\
\midrule
Mfg.\ Hub E-1 Nat.\ Graphite (\texttt{250410}, $\$ \text{M}$) & Dec 2023 &  25.73 &  14.06 & $-45.35\%$ & $F = 28.839$ \\
Mfg.\ Hub E-1 Nat.\ Graphite (\texttt{250410}, kTon)    & Dec 2023 &  15.28 &   9.96 & $-34.77\%$ & $F = 12.098$ \\
Global Li Carbonate (\texttt{283691}, UV $\$/\text{kg}$) & Jul 2023 &  25.95 &  11.17 & $-56.95\%$ & $F = 19.152$ \\
Global Black Mass (\texttt{854914}, $\$ \text{M}$)        & Jan 2024 &   1.35 &   2.06 & $+52.80\%$ & $F = 3.848$ \\
NA-1 Imports from E-1 (\texttt{850760}, $\$ \text{M}$)    & Jan 2025 & 905.07 & 992.16 & $+9.62\%$  & $F = 0.388$ \\
\bottomrule
\end{tabular}%
}
\end{table}

\subsection{Midstream S-Curve Capture and High-Frequency Structural Breaks}

\begin{figure}[t]
\centering
\includegraphics[width=\textwidth]{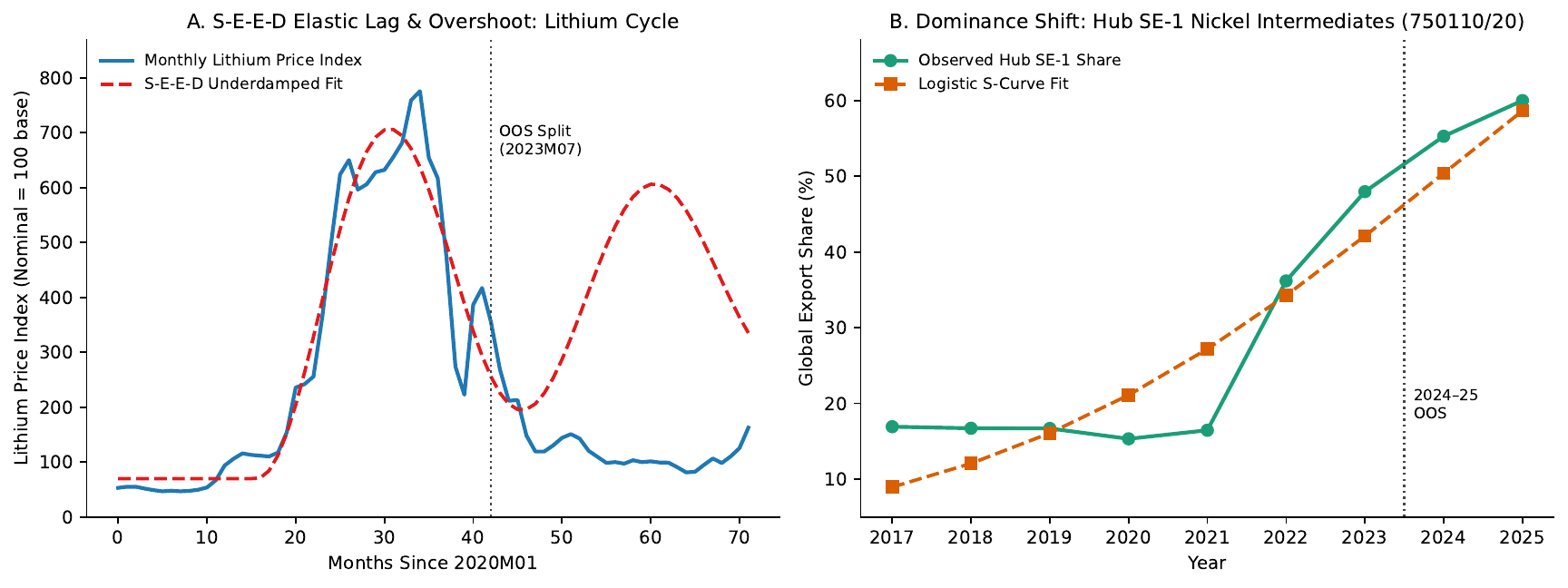}
\caption{Second-order underdamped lithium price overshoot fit with 2023M07 out-of-sample split (Panel A) and Hub SE-1 nickel intermediate logistic S-curve dominance shift through 2025 (Panel B).}
\label{fig:fig4}
\end{figure}

In contrast to upstream price instability, midstream refining market capture exhibits high logistic predictability \citep{meadows1970dynamics}. Following raw nickel ore export restrictions and high-pressure acid leach commissioning in Southeast Asian Processing Hub SE-1, its global export share of nickel mattes and sinters (\texttt{750110}+\texttt{750120}) surged from $16.9\%$ (2017) and $16.5\%$ (2021) to $36.2\%$ (2022) and $48.0\%$ (2023). Fitting $S(t) = K / [1 + \exp(-r(t - t_{\text{mid}}))]$ with carrying ceiling $K=1.0$ strictly through 2023 estimates expansion velocity $r=0.3336\text{/yr}$ and midpoint inflection $t_{\text{mid}}=2023.95$, forecasting 2024--2025 market share out of sample at $\text{MAE}=0.0313$ ($3.13\text{ percentage points}$) against realized $55.3\%$ (2024) and $60.0\%$ (2025) capture (Figure~\ref{fig:fig4}B).

Monthly customs Chow break tests across 2021--2025 (Table~\ref{tab:seed_breaks} Panel~B) reinforce both mechanisms. Export licensing enacted in December 2023 abruptly lowered Mfg.\ Hub E-1 natural graphite (\texttt{250410}) shipments by $-45.35\%$ in value ($F=28.839$) and $-34.77\%$ in tonnage ($F=12.098$), while global lithium carbonate (\texttt{283691}) unit values fell $-56.95\%$ from $\$25.95/\text{kg}$ to $\$11.17/\text{kg}$ ($F=19.152$) after mid-2023 and global black-mass recovery (\texttt{854914}) rose $+52.80\%$ ($F=3.848$). Comparing 2025 NA-1 monthly cell imports from E-1 ($\$992.16\text{M/mo}$) against the entire 2021--2024 baseline ($\$905.07\text{M/mo}$) registers an insignificant Chow $F=0.388$ only because steep 2021--2024 baseline expansion masks the $-27.7\%$ retraction relative to the 2024 peak ($\$1{,}371.50\text{M/mo}$).

Figure~\ref{fig:fig4} summarizes this dynamical contrast cleanly: decentralized global extraction cycles depart from symmetric damped oscillation once sunk overcapacity induces hysteresis (Panel~A), whereas coordinated domestic mineral refining follows its pre-2024 logistic S-curve within $3.2\text{ percentage points}$ into 2025 (Panel~B).

\subsection{Methodological Limitations and Boundary Conditions}

Three boundary conditions delimit these findings. First, because CEPII BACI \texttt{V202601} terminates in 2024, all 2025 figures rely on un-reconciled UN Comtrade declarations whose mirror gaps can revise slightly as late reporters file. Second, circular scrap headings (\texttt{854913}, \texttt{854914}, \texttt{854919}) entered HS nomenclature only in 2022 and still exhibit sparse two-sided coverage ($12.55\%$--$20.39\%$), preventing multi-year closed-loop forecasting. Third, cross-border trade statistics capture traded bottlenecks rather than captive domestic transfers inside vertically integrated cell manufacturers, and linear second-order response equations break symmetry wherever sunk processing investments generate exit hysteresis.

\section{Conclusion}

Integrating 17 HS6 headings across $157{,}608$ annual and $452{,}298$ monthly records over 2017--2025 demonstrates that global battery mineral supply chains operate as a tightly coupled three-stage structural system. First, national economies partition reliably into four durable functional archetypes ($\text{Bootstrap ARI}=0.9954$, $88.73\%$ persistence in 2025). Second, bipartite concentration has nearly doubled in downstream cells ($\text{HHI}=0.3873$) around Manufacturing Hub E-1, while out-of-sample forecasting proves that revealed chemical capabilities predict newly activated 2024--2025 corridors ($\text{AUROC}=0.9096$ and $0.9238$, Precision$@50=1.00$) better than structural gravity or neural baselines. Third, extreme 2025 Market NA-1 tariff wedges redirect billions of dollars across existing Asian capability hubs within a single year rather than dismantling trade reliance, while gestation delays drive underdamped upstream mineral price overshoots ($\zeta=0.0692$) alongside durable S-curve midstream dominance shifts ($60.0\%$ nickel intermediate share). Uniting these three empirical stages with forensic mirror calibration offers policymakers and industrial analysts a transparent, reproducible benchmark for supply-chain stress testing.

\appendix

\section{Bilateral Mirror Reconciliation and Cross-Source Coverage Audit}
\label{app:mirror}

Table~\ref{tab:mirror_audit} summarizes the pre-modeling data hygiene audit across raw UN Comtrade bilateral mirror declarations (2017--2025, $N=157{,}331$ dyad-product-year keys) and cross-source overlap against mirror-reconciled CEPII BACI \texttt{V202601} over 2017--2024 ($N=139{,}344$ keys). Bilateral mirror statistics report two-sided reporting rates alongside exporter-only and importer-only percentages, median absolute log valuation discrepancies ($|\ln(M_{\text{CIF}}/X_{\text{FOB}})|$), and cumulative dollar valuation gaps by supply-chain tier. Cross-source alignment remains above $94.7\%$ across primary and manufactured goods, while retaining Comtrade-only records preserves $3.70\%$--$5.17\%$ of bilateral corridors absent from BACI reconciliation.

\begin{table}[h!]
\centering
\caption{Tier-Level Bilateral Mirror Reconciliation (2017--2025) and BACI-vs.-Comtrade Coverage (2017--2024)}
\label{tab:mirror_audit}
\resizebox{\textwidth}{!}{%
\begin{tabular}{lccccccccc}
\toprule
Tier & Dyad-Years & Both (\%) & Exp-Only (\%) & Imp-Only (\%) & Med.\ $|\ln(M/X)|$ & Cum.\ Gap ($\$ \text{B}$) & Dyads (17--24) & Both Src.\ (\%) & Comtrade-Only (\%) \\
\midrule
Upstream   &  50,634 & 40.42 & 23.98 & 35.59 & 0.730 &  99.50 &  45,243 & 95.14 & 4.69 \\
Midstream  &  47,739 & 40.44 & 24.16 & 35.40 & 0.463 & 137.17 &  42,534 & 95.98 & 3.70 \\
Downstream &  56,545 & 51.77 & 23.16 & 25.06 & 1.137 & 269.14 &  49,721 & 94.77 & 5.17 \\
Circular   &   2,413 & 14.63 & 38.87 & 46.50 & 1.207 &   0.82 &   1,846 & 92.80 & 4.93 \\
\midrule
Overall    & 157,331 & 44.11 & 23.97 & 31.92 & --    & 506.63 & 139,344 & 95.24 & 4.56 \\
\bottomrule
\end{tabular}%
}
\end{table}

\bibliography{references}

\end{document}